\documentclass[aps,pre,twocolumn,superscriptaddress,nofootinbib]{revtex4-2}

\usepackage{amsmath,amssymb,amsthm}
\usepackage{bm}
\usepackage{graphicx}
\usepackage{hyperref}
\hypersetup{
  colorlinks=true,
  linkcolor=blue,
  citecolor=blue,
  urlcolor=blue
}

\newtheorem{theorem}{Theorem}
\newtheorem{corollary}{Corollary}

\newcommand{\E}{\mathbb{E}}
\newcommand{\C}{\mathbb{C}}
\newcommand{\R}{\mathbb{R}}
\newcommand{\diag}{\operatorname{diag}}
\newcommand{\Span}{\operatorname{span}}
\newcommand{\ImT}{\operatorname{Im}}

\begin{document}

\title{Universal Properties of the Flag of a Unitarily Invariant Ensemble of Random Matrices}

\author{A.~S.~Il'yn}
\email{asil72@mail.ru}
\affiliation{P.~N.~Lebedev Physical Institute of RAS, Leninskij prospekt 53, Moscow 119991, Russia}
\affiliation{National Research University Higher School of Economics, Myasnitskaya 20, Moscow 101000, Russia}

\author{A.~V.~Kopyev}
\email{kopyev@lpi.ru}
\affiliation{P.~N.~Lebedev Physical Institute of RAS, Leninskij prospekt 53, Moscow 119991, Russia}

\author{V.~A.~Sirota}
\email{sirota@lpi.ru}
\affiliation{P.~N.~Lebedev Physical Institute of RAS, Leninskij prospekt 53, Moscow 119991, Russia}

\author{K.~P.~Zybin}
\email{zybin@lpi.ru}
\affiliation{P.~N.~Lebedev Physical Institute of RAS, Leninskij prospekt 53, Moscow 119991, Russia}
\affiliation{National Research University Higher School of Economics, Myasnitskaya 20, Moscow 101000, Russia}

\date{\today}

\begin{abstract}
We consider the properties of correlators constructed from the set of leading principal minors of a random Gram matrix (the flag) for an arbitrary unitarily invariant ensemble (UIE). It is shown that the mathematical expectation of a certain special power-law combination of the flag elements is a symmetric function of the exponents. The proof is based on a reduction to the action of $U(2)$ in two-dimensional subspaces, factorization of the flag elements, and evaluation of integrals over the Haar measure. As a consequence, nontrivial stochastic identities valid for the flag elements of an arbitrary UIE of complex matrices are obtained. These results may find application in quantum tomography and in the statistical theory of complex quantum systems.
\end{abstract}

\maketitle

\section{Introduction}

Ensembles of random matrices invariant under certain symmetry groups arise in many physical problems. For example, ensembles of real matrices invariant under the group $O(3)$ and its subgroups are widely used in the theory of turbulence and stochastic transport in random media \cite{Zeldovich1984}. In a series of recent papers, the authors of the present article obtained certain universal properties of the flag of such ensembles \cite{Theorem2024}. These properties made it possible to find nontrivial stochastic integrals and identities that are related to the formation of coherent structures in random media and flows and are closely connected with the phenomenon of intermittency \cite{Usp2025,DDbook}.

The present work is devoted to generalizing these results to the case of ensembles of complex matrices invariant under the unitary group $U(n)$ or only under its subgroup $U(2)$. Such ensembles arise, for example, in quantum tomography (the Hilbert--Schmidt ensemble and others) and in the statistical theory of complex quantum systems \cite{Oxford,HS1,HS2,HS3}.

\section{The flag of an operator}
\label{sec:flag}

Let $Q:\C^n\to\C^n$ be a linear map and let $e_1,\dots,e_k$ be some orthonormal basis in $\C^n$.

Consider the sequence of areas of complex parallelograms spanned by the vectors $Q(e_1),\dots,Q(e_k)$:
\begin{multline}
s_0=1,\quad\dots,\quad
s_k=\|Q(e_1)\wedge\dots\wedge Q(e_k)\|,\\
\dots,\quad
s_n=\|Q(e_1)\wedge\dots\wedge Q(e_n)\|.
\label{eq:flagdef}
\end{multline}
We shall call this sequence the \emph{flag of the operator $Q$} in the basis $e_1,\dots,e_k$. Let $Q$ be the matrix of the operator $Q$ in this basis. Then the squares of the flag elements are equal to the leading principal minors of the positive semidefinite Gram matrix $Q^+Q$:
\begin{equation}
s_k^2=|Q^+Q|_k,\qquad k=1,\dots,n.
\label{eq:minors}
\end{equation}

The flag of an operator is closely related to the Iwasawa decomposition of the matrix $Q$:
\begin{equation}
Q=RDZ,
\label{eq:iwasawa}
\end{equation}
where $R\in U(n)$, $Z$ is an upper-triangular matrix with units on the main diagonal, and $D=\diag\{d_1,\dots,d_n\}$,
\begin{equation}
d_1\ge 0,\ \dots,\ d_n\ge 0.
\label{eq:dnonneg}
\end{equation}
Then
\begin{equation}
s_k=d_1\cdots d_k.
\label{eq:skdk}
\end{equation}
Here the real positive numbers
\begin{equation}
d_k=\frac{s_k}{s_{k-1}}
\label{eq:dk}
\end{equation}
are the distances from the vector $Q(e_k)$ to the subspace $\Span(Q(e_1),\dots,Q(e_{k-1}))$.

Thus the flag is a characteristic of the operator tied to a specific orthonormal basis. This distinguishes it from basis-independent quantities such as the singular values $\lambda_k$, which, in finite dimension, can be distributed arbitrarily and exhibit universal properties only for matrices of large dimension $n\to\infty$ \cite{Oxford}.

\section{Symmetry of the unitary isotropic random flag}
\label{sec:symmetry}

\begin{theorem}
\label{thm:main}
Let $Q$ be a random complex $n\times n$ matrix whose probability measure is invariant under right shifts by unitary matrices $U\in U(n)$,
\begin{equation}
\rho(Q)=\rho(QU),
\label{eq:rightinv}
\end{equation}
or under conjugation (unitary isotropy),
\begin{equation}
\rho(Q)=\rho(U^{-1}QU).
\label{eq:isotropy}
\end{equation}
In addition, we assume that the measure of singular matrices with zero determinant is zero. Denote the flag elements combination:
\begin{multline}
S(m,Q)=s_1^{m_1-m_2-2}s_2^{m_2-m_3-2}\cdots s_n^{m_d+2n}\\
=d_1^{m_1+2}d_2^{m_2+4}\cdots d_n^{m_n+2n},
\label{eq:Sdef}
\end{multline}
where $m=(m_1,\dots,m_n)\in\C^n$.
Then, for any dimension $n$ the correlator
$\E\,S(m,Q),$
is a symmetric function of $m_1,m_2,\dots,m_n$.
\end{theorem}

We note that for real isotropic ensembles the exponents in the correlators differ from \eqref{eq:Sdef} \cite{Theorem2024,Usp2025}; in that case
\begin{multline}
S_{\R}(m,Q)=s_1^{m_1-m_2-1}s_2^{m_2-m_3-1}\cdots s_n^{m_n+n}\\
=d_1^{m_1+1}d_2^{m_2+2}\cdots d_n^{m_n+n}.
\label{eq:Sreal}
\end{multline}

\begin{corollary}
\label{cor:identities}
Consider the set $m_k=-2k$, $k=1,\dots,n$, which nullifies the exponents in \eqref{eq:Sdef}. For this set,
\begin{equation}
\E\,S(-2,\dots,-2n,Q)=1.
\label{eq:nullify}
\end{equation}
From the theorem it then follows that there hold $n!-1$ nontrivial stochastic identities of the form
\begin{equation}
\E\,S(-2\sigma(1),\dots,-2\sigma(n),Q)=1,
\label{eq:identities}
\end{equation}
where $\sigma$ is some permutation of the numbers $1,\dots,n$.
\end{corollary}

For example, from invariance under cyclic permutations of the form
\begin{multline}
\sigma_k:\ 1,\dots,n-k,n-k+1,\dots,n\\
\longmapsto n-k+1,\dots,n,1,\dots,n-k,
\label{eq:cyclic}
\end{multline}
$k=1,\dots,n-1$, there follows the identity
\begin{equation}
\E\,s_k^{-2n}s_n^{2k}=1,\qquad k=1,\dots,n-1.
\label{eq:cyclicidentity}
\end{equation}
We note that for real isotropic ensembles this identity differs in degree:
\begin{equation}
\E\,s_k^{-n}s_n^{k}=1,\qquad k=1,\dots,n-1.
\label{eq:cyclicreal}
\end{equation}

\section{Proof of Theorem 1}
\label{sec:proof}

\subsection{Reduction}
\label{sec:reduction}

The symmetric group is generated by pairwise permutations, so it suffices to prove the symmetry only for pairwise permutations of adjacent arguments $m_p\leftrightarrow m_{p+1}$, $p=1,\dots,n-1$.

Fix $p$ and consider unitary transformations $h$ in the planes $\Span(e_p,e_{p+1})$. From the invariance of the measure and the definition \eqref{eq:flagdef} of $s_p$ it follows that
\begin{equation}
\E\,S(m,Q)=\E\,S(m,Qh)\qquad\forall h\in U(2),
\label{eq:invariance}
\end{equation}
and therefore the same holds for the integral
\begin{equation}
\E\,S(m,Q)=\E\int_{U(2)}\mathrm{d}h\,S(m,Qh),
\label{eq:integralform}
\end{equation}
where $\mathrm{d}h$ is the Haar measure on $U(2)$.

Therefore, to prove the theorem it suffices to prove that the value of the integral
\begin{equation*}
\int_{U(2)}\mathrm{d}h\,S(m,Qh)
\label{eq:integralQ}
\end{equation*}
does not change under the permutation $m_p\leftrightarrow m_{p+1}$ for any fixed (nonrandom) matrix $Q$.

Moreover, since $s_k(Qh)$ does not depend on $h$ for $p\ne k$, it suffices to prove the symmetry of the integrals (we discard the common factor that does not depend on $m_p$ and $m_{p+1}$)
$$s_{p-1}^{-m_p}s_{p+1}^{m_{p+1}}
\int_{U(2)}\mathrm{d}h\,s_p^{m_p-m_{p+1}-2}(h),$$
where 
$s_p(h):=s_p(Qh).$
Denote $m_p-m_{p+1}=\alpha$, $m_p+m_{p+1}=\beta$. Then
\begin{multline}
s_{p-1}^{-m_p}s_{p+1}^{m_{p+1}}
\int_{U(2)}\mathrm{d}h\,s_p^{m_p-m_{p+1}-2}(h)\\
=s_{p-1}^{-\frac{\alpha+\beta}{2}}s_{p+1}^{\frac{\beta-\alpha}{2}}
\int_{U(2)}\mathrm{d}h\,s_p^{\alpha-2}(h),
\label{eq:alphabeta}
\end{multline}
and it suffices to prove that the function
\begin{equation}
F(\alpha)=s_{p-1}^{-\alpha/2}s_{p+1}^{-\alpha/2}I(\alpha),
\label{eq:Falpha}
\end{equation}
where
\begin{equation}
I(\alpha)=\int_{U(2)}\mathrm{d}h\,s_p^{\alpha-2}(h),
\label{eq:Ialpha_def}
\end{equation}
is an even function of $\alpha$.
To this end, we need to understand the structure of $s_p(h)$.

\subsection{Factorization of the flag elements}
\label{sec:factorization}

Consider the sequence of nested subspaces
\begin{equation}
V_1\subset\dots\subset V_n,\qquad V_k=\Span(Qe_1,\dots,Qe_k).
\label{eq:nested}
\end{equation}
For $h\in U(2)$, consider the set of unit vectors $u(h)=he_p\in S^3\subset\Span(e_p,e_{p+1})$. Then
\begin{equation}
s_p(h)=\|Qe_1\wedge\dots\wedge Qe_{p-1}\wedge Qu(h)\|
\label{eq:sph}
\end{equation}
is the $p$-volume of the parallelepiped spanned by $Qe_1,\dots,Qe_{p-1},Qu(h)$.

Decompose
\begin{equation}
Qu(h)=P_{p-1}Qu(h)+\tilde u,
\label{eq:decompose}
\end{equation}
where $P_{p-1}$ is the projector onto $(V_{p-1})^\perp$ and $\tilde u\in V_{p-1}$. Since $P_{p-1}Qu(h)\in(V_{p-1})^\perp$, the quantity $s_p(h)$ factorizes:
\begin{equation}  
s_p(h)=\|Qe_1\wedge\dots\wedge Qe_{p-1}\|
\|P_{p-1}Qu(h)\|.
\label{eq:factorization}
\end{equation} 
Consider the operator $T=P_{p-1}Q$ and restrict it to $\Span(e_p,e_{p+1})$:
\begin{equation}
T:\Span(e_p,e_{p+1})\longrightarrow(V_{p-1})^\perp.
\label{eq:Tdef}
\end{equation}
Thus
\begin{equation}
s_p(h)=s_{p-1}\|Tu(h)\|.
\label{eq:spT}
\end{equation}
Next we factorize $s_{p+1}$. Since $\ImT T\subset(V_{p-1})^\perp$,
\begin{equation}
s_{p+1}=s_{p-1}\|Te_p\wedge Te_{p+1}\|.
\label{eq:sp1}
\end{equation}
Choose some orthonormal basis $w_1,w_2$ in $\ImT T=V_{p+1}\cap(V_{p-1})^\perp$ and consider the matrix of the linear map $T$ in the bases $e_p,e_{p+1}$ and $w_1,w_2$:
\begin{equation}
Te_p=aw_1+cw_2,\qquad Te_{p+1}=bw_1+dw_2.
\label{eq:Tmatrix}
\end{equation}
Then
\begin{equation}
\|Te_p\wedge Te_{p+1}\|=|ad-bc|\,\|w_1\wedge w_2\|=|\det T|.
\label{eq:detT}
\end{equation}
From \eqref{eq:spT} we then obtain
\begin{equation}
|\det T|=s_{p+1}/s_{p-1}.
\label{eq:detT2}
\end{equation}
Furthermore, any $2\times 2$ matrix $T$ can be uniquely represented in the form of a singular value decomposition:
\begin{equation}
T=U\Sigma O,\qquad U,O\in U(2),
\label{eq:SVD}
\end{equation}
\begin{equation}
\Sigma=\begin{pmatrix}\lambda_1&0\\0&\lambda_2\end{pmatrix},
\qquad\lambda_1\ge\lambda_2\ge 0.
\label{eq:Sigma}
\end{equation}
Here
\begin{equation}
|\det T|=\lambda_1\lambda_2=\frac{s_{p+1}}{s_{p-1}}.
\label{eq:detT3}
\end{equation}

\subsection{Integration over the Haar measure}
\label{sec:haar}

Now the factor in \eqref{eq:spT} is
\begin{multline}
\|Tu(h)\|^2=\|\Sigma Ou(h)\|^2\\
=\lambda_1^2|(Ou(h))_1|^2+\lambda_2^2|(Ou(h))_2|^2,
\label{eq:Tu2}
\end{multline}
where $(Ou(h))_k$ are the coordinates of $Ou(h)$ in the basis $e_p,e_{p+1}$.

From \eqref{eq:Falpha}, \eqref{eq:spT}, and the invariance of the Haar measure we then obtain
\begin{multline}
I(\alpha)=s_{p-1}^{\alpha-2}\int_{u(h)}\mathrm{d}h\\
\times\bigl(\lambda_1^2|u_1(h)|^2+\lambda_2^2|u_2(h)|^2\bigr)^{\frac{\alpha-2}{2}}.
\label{eq:Ialpha}
\end{multline}
Let us now choose the parametrization of $U(2)$:
\begin{multline}
h=e^{i\psi}\begin{pmatrix}
e^{i\theta_1}\cos\varphi & -e^{-i\theta_2}\sin\varphi\\
e^{i\theta_2}\sin\varphi & e^{-i\theta_1}\cos\varphi
\end{pmatrix},\\
\varphi\in[0,\pi/2),\quad\theta_1,\theta_2,\psi\in[0,2\pi).
\label{eq:parametrization}
\end{multline}
With this parametrization, in the basis $e_p,e_{p+1}$ we have
\begin{equation}
u(h)=e^{i\psi}(e^{i\theta_1}\cos\varphi,\,e^{i\theta_2}\sin\varphi).
\label{eq:uh}
\end{equation}
The explicit form of the Haar measure is
\begin{equation} 
\mathrm{d}h=\frac{1}{(2\pi)^3}\sin 2\varphi
\mathrm{d}\varphi\,\mathrm{d}\theta_1\,\mathrm{d}\theta_2\,\mathrm{d}\psi,
\label{eq:haarmeasure}
\end{equation} 
and therefore, from \eqref{eq:Ialpha},
\begin{multline}
I(\alpha)=s_{p-1}^{\alpha-2}\int_0^{\pi/2}\mathrm{d}\varphi\,
\bigl(\sigma_1^2\cos^2\varphi+\sigma_2^2\sin^2\varphi\bigr)^{\frac{\alpha-2}{2}}\\
\times\sin 2\varphi\,\mathrm{d}\varphi.
\label{eq:Ialpha2}
\end{multline}
By the substitution
\begin{equation}
\lambda_1^2\cos^2\varphi+\lambda_2^2\sin^2\varphi=y,
\label{eq:substitution}
\end{equation}
this integral can be evaluated exactly:
\begin{equation}
I(\alpha)=s_{p-1}^{\alpha-2}\,\frac{2}{\alpha}\,
\frac{\lambda_1^\alpha-\lambda_2^\alpha}{\lambda_1^2-\lambda_2^2}.
\label{eq:Ialpha3}
\end{equation}
Hence
\begin{equation}
I(-\alpha)=s_{p-1}^{-\alpha-2}(\lambda_1\lambda_2)^{-\alpha/2}
\frac{\lambda_1^\alpha-\lambda_2^\alpha}{\lambda_1^2-\lambda_2^2}.
\label{eq:Iminusalpha}
\end{equation}
But, according to \eqref{eq:detT3},
\begin{equation}
\lambda_1\lambda_2=\frac{s_{p+1}}{s_{p-1}},
\label{eq:lambda12}
\end{equation}
and therefore
\begin{equation}
I(-\alpha)=s_{p-1}^{-\alpha}s_{p+1}^{-\alpha}I(\alpha).
\label{eq:Irelation}
\end{equation}
Whence, from \eqref{eq:Falpha}, we finally obtain the required property
\begin{equation}
F(-\alpha)=F(\alpha).
\label{eq:Feven}
\end{equation}

Thus we have proved the symmetry of $\E\,S(m,Q)$ for pairwise permutations of adjacent arguments $m_p\leftrightarrow m_{p+1}$, $p=1,\dots,d-1$. Such permutations generate the entire symmetric group, so the theorem is proved.

\subsection{Partial symmetry}
\label{sec:partial}

As we have seen, the proof of the theorem is based on the reduction of the full unitary group to $U(2)$. It follows that for ensembles partially invariant under unitary rotations in the planes $\Span(e_p,e_{p+1})$, the stochastic identities of the form
\begin{equation}
\E\,s_{p-1}^{2}s_p^{-4}s_{p+1}^{2}=1,\qquad p=1,\dots,n-1,
\label{eq:partial}
\end{equation}
which are obtained from the pairwise permutations $m_p\leftrightarrow m_{p+1}$, remain valid.

\section{Conclusion}
\label{sec:conclusion}

In this work we have proved a theorem on the symmetry of the characteristic correlators of a UIE. It is shown that the mathematical expectation of a certain special power-law combination of the flag elements is a symmetric function of the exponents. The relations obtained are universal in character and do not depend on the specific properties of the UIE. Moreover, despite the fact that the definition of the operator flag presupposes the choice of a specific basis, the correlation relations found do not depend on this choice. We emphasize that the correlation relations obtained are not reducible to relations between singular or eigenvalues; they reflect finer properties of the UIE.

In conclusion, we point out several directions of possible applications of this result.

First, in quantum tomography the identities found can serve as tests of whether a random density matrix $\rho$ belongs to a UIE, just as in the theory of turbulence they served as tests of local isotropy of a turbulent flow \cite{Flow2025}.

Indeed, if, for example, we set
\begin{equation}
Q=\sqrt{\rho},
\label{eq:Qrho}
\end{equation}
then for the minors of the Gram matrix $Q^+Q=\rho$,
\begin{equation}
s_k^2=|\rho|_k,\qquad k=1,\dots,n,
\label{eq:rhominors}
\end{equation}
the identities \eqref{eq:identities} hold for the density matrix, and in the particular case,
\begin{equation}
\E\left(\frac{\det\rho}{\rho_{11}^n}\right)=1.
\label{eq:detrho}
\end{equation}
A deviation from these identities will serve as evidence of the existence of distinguished directions in the state space of the ensemble under study.

Second, in the statistical theory of complex systems (quantum chaos and mixing), the symmetry of the correlators may help in obtaining exact estimates for the joint distributions of matrix elements and minors of the evolution operator (in the presence of dissipation) and of other random matrices arising in the description of quantum systems with mixing, provided that they belong to a UIE.

We emphasize once again that what is at issue is not the spectral properties of random matrix ensembles but the correlation properties of the flag elements---the statistics of the leading principal minors of the Gram matrix. This is precisely what makes the identities obtained interesting for problems of quantum tomography and the statistical theory of complex quantum systems: they diagnose the isotropy of the ensemble in state space rather than spectral properties, and therefore are not reducible to the known relations for singular values or eigenvalues~\cite{Oxford}.

\section{Acknowledgments}

The work of A.S.I., A.V.K and V.A.S. was supported by RSF Grant~No.~26-72-10146. 


\end{document}